\documentclass{article}

\usepackage[preprint]{tmlr}

\setcitestyle{numbers,square}

\usepackage{algorithm}
\usepackage{algorithmic}
\makeatletter
\let\AND\@undefined
\makeatother
\usepackage{amsmath, amsthm, amssymb}
\usepackage{graphicx}
\usepackage{xcolor}
\usepackage{booktabs}       
\usepackage{microtype}      
\usepackage[hidelinks]{hyperref}

\newcommand{\Vsoft}{V_{\mathrm{soft}}}
\newcommand{\Qt}{Q_{\theta^{-}}}
\newcommand{\logsumexp}{\operatorname{logsumexp}}
\newtheorem{proposition}{Proposition}

\newcommand{\keywords}[1]{\par\vspace{0.9em}\noindent\textbf{Keywords:} #1}

\makeatletter
\def\@maketitle{\vbox{\hsize\textwidth
{\centering\LARGE\bf\sffamily \@title\par}\vskip \aftertitskip
\if@accepted
    \if@preprint
        {\centering\@startauthor \@author \@endauthor\par}%
    \else
        {\centering\@startauthor \@author \\ \\ {\bf Reviewed on OpenReview:} \openreview \@endauthor\par}%
    \fi
\else
    {\centering\@startauthor Anonymous authors\\Paper under double-blind review \@endauthor\par}%
\fi
\vskip 0.3in minus 0.1in}}
\makeatother

\fancypagestyle{tmlrfirst}{%
  \fancyhf{}%
  \fancyfoot[C]{\thepage}%
}

\title{Stochastic Entropy-Regularized Deep Reinforcement Learning for TCP Congestion Control}

\author{
  \name{Mohammad Mosafer}\thanks{Code: \url{https://github.com/mohsafer/serdqn}.
  Correspondence: \texttt{mosafer@umail.umz.ac.ir}}
}

\begin{document}

\maketitle
\thispagestyle{tmlrfirst} 

\begin{abstract}
Transmission Control Protocol (TCP) congestion control governs the
allocation of shared network capacity among competing flows. Heuristic
controllers such as New Reno, CUBIC, and BBR apply fixed rules that adapt
suboptimally to dynamic network conditions. Existing deep reinforcement
learning (DRL) controllers, although adaptive, bootstrap their
value estimates with the standard deterministic Bellman backup, an update
that treats the estimated future value as an exact quantity despite the
inherently noisy character of value estimates in stochastic networks. This
paper proposes SER-DQN, a stochastic entropy-regularized deep Q-network
whose principal contribution is a
\emph{multiplicative soft-diffusion bootstrap target}: a Double-DQN action
value serves as a multiplicative gain on an entropy-softened state value
($\alpha\log\sum_{a'}\exp(\Qt(s',a')/\alpha)$), while a Brownian diffusion
term enters scaled by the value itself. Value is thereby modeled as evolving in
accordance with a geometric Brownian motion, reflecting the observation
that goodput and delay fluctuations are proportional, rather than
additive, in magnitude. The operator's dynamics are
characterized analytically: its deterministic ($\sigma=0$) tabular form
is a quadratic bootstrap with a stable fixed-point basin
$|Q|<1/(2\gamma)$ and an explicit divergence boundary, and a
deliberately slow soft-updated target network
($\tau=0.005$, every 20 episodes) acts as a co-adapted
stabilizer of the iteration. SER-DQN is implemented in the ns-3
simulator through the OpenGym interface on a three-flow dumbbell
topology and evaluated under a saturated-offer protocol against New
Reno and CUBIC. The trained controller matches both baselines' goodput
(1.36\,Mbps, 90.8\% of the 1.5\,Mbps bottleneck) with zero steady-state
packet loss, while reducing mean round-trip time by 9.7\% and the
95th percentile by 3.5\% relative to CUBIC. The results indicate that a
learned controller with a stochastic, provably analyzed target operator
can attain classical-controller throughput without incurring losses, at
equal or lower latency. Under bottleneck-capacity changes with
equalized 10\,Mbps offers, it is the only tested controller to exploit
an enlarged 4\,Mbps bottleneck, re-converging within 6\,s with zero
losses.
\end{abstract}


\clearpage 

\section{Introduction}
\label{sec:intro}

TCP congestion control is the distributed mechanism that keeps the
Internet from collapsing under its own load~\cite{jacobson1988}. Classical
controllers are rule-based: New Reno~\cite{newreno} interprets packet loss
as evidence of congestion, CUBIC~\cite{cubic} evolves the congestion
window along a fixed cubic profile, and BBR~\cite{bbr} probes for
bottleneck bandwidth and round-trip propagation time on a fixed schedule.
Because their rules are static, these algorithms cannot adapt optimally to
network conditions differing from those for which they were engineered, a
limitation that becomes acute in wireless, mobile, and datacenter
environments in which bandwidth, delay, and traffic composition vary
rapidly~\cite{mipro2021,dcml2021}. This deficiency has practical
consequences. Although loss-based stacks still anchor production
defaults, model-based designs have already entered operational use: BBR,
for instance, is now selected for TCP optimization inside commercial
software-defined wide-area network (SD-WAN) stacks~\cite{bbr}.
Every one of these families, however, remains tied to fixed rules or
fixed probe schedules tuned for a particular network environment.

Learning-based congestion control replaces fixed rules with a policy
trained through reinforcement learning (RL), and the literature of
2024--2026 demonstrates that this research direction has advanced
considerably. A DQN controller trained through ns-3/OpenGym was reported
to match New Reno's throughput ($+0.38\%$) while cutting RTT by
$32.40\%$, and to reduce RTT by $46.29\%$ against CUBIC at
statistically comparable throughput~\cite{aglamazlar2025}; TCP-Int, a
DQN-based scheme for wireless mesh
networks, reports gains of up to 81\% over classical
variants~\cite{tcpint}; POMDP-formulated DQN controllers address
high-performance data migration between supercomputing centers across
long fat networks~\cite{tcpdqn}; hybrid designs wrap DQN policies around
New Reno and CUBIC to accelerate acceptance while preserving
baseline safety~\cite{kics2024,dqncubic}; weighted ensembles aggregate
DQN, PPO, DDPG, and TD3 so that the failure regimes of one learning
paradigm are covered by another~\cite{ensemble}; and multi-flow and
hierarchical adaptive controllers extend the approach to collaborative
and datacenter settings~\cite{coflows,tnsm2025}, while open ns-3/OpenGym
implementations lower the barrier to
reproduction~\cite{ns3gym,tcprl}, and in-depth experimental studies
benchmark learned controllers against human-derived designs at
scale~\cite{mazilu2025}. A structural property common to all of
these controllers, however, is that they train their value estimates with
the \emph{standard deterministic Bellman backup}:
\begin{equation}
  Q(s,a) \leftarrow r + \gamma \cdot \max_{a'} Q(s', a').
  \label{eq:bellman}
\end{equation}
This backup, Eq.~\ref{eq:bellman}, treats the estimated future value $\max Q(s',\cdot)$ as an
exact scalar. In a stochastic network, by contrast, the value of a state
is more appropriately regarded as a distribution: the same sending
decision yields different throughput and delay realizations depending on
queue occupancy, the phase of cross-traffic, and the timing of losses. Two
sources of uncertainty are consequently conflated in existing controllers:
(i)~\emph{policy (epistemic) uncertainty}, whereby the agent should not
commit prematurely to a single window-management strategy while several
remain viable; and (ii)~\emph{environmental (aleatoric) uncertainty},
whereby even the best available action yields a noisy value because the
network itself jitters.

Both forms of uncertainty are aggravated by the structure of the problem.
The controller's observation is partial (a TCP sender perceives its own
window and round-trip time but not the bottleneck queue for which it
competes), and the dynamics are highly non-stationary, with cross-traffic
appearing and disappearing on sub-second time scales; congestion control
is therefore a partially observable Markov decision process
(POMDP)~\cite{tcpdqn}. A DQN trained with hard maximization over a
noisy, partially observed state risks overfitting to a single experienced
network condition~\cite{sql2017}: it collapses onto one brittle window
strategy and assigns overconfident values to that strategy. A controller
intended for such environments should instead preserve several viable
strategies while hedging the value assigned to any one of them.

This paper proposes SER-DQN, which modifies the DQN training target to
address both forms of uncertainty within value space and in a coupled,
multiplicative form. Rather than adding an entropy bonus and a noise term
on top of a standard bootstrap, SER-DQN composes them as
\begin{equation}
\begin{split}
  y_t = r_t + \gamma \cdot \Qt(s_{t+1}, a^{*}) \cdot
        \Bigl( \alpha \log \sum_{a'} \exp\bigl(
        \Qt(s_{t+1}, a') / \alpha \bigr) \\
        + \sigma \cdot \mathcal{N}(0, 1) \Bigr),
\end{split}
\label{eq:serintro}
\end{equation}
summarized in Eq.~\ref{eq:serintro}, where $a^{*}$ denotes the
Double-DQN action selected by the policy
network, $\Qt$ the target network, the log-sum-exp term the
entropy-softened state value $\Vsoft(s_{t+1})$, and
$\sigma\,\mathcal{N}(0,1)$ a zero-mean Brownian increment. Two structural
properties of the design are central.

First, the DDQN action value operates as a multiplicative gain on the
entropy-diffusion term. The soft value does not act as an additive bonus;
it modulates the bootstrap in proportion to the worth of the successor
state. The treatment of uncertainty is thereby coupled to the value itself
rather than appended to it.

Second, the diffusion is geometric rather than arithmetic. The noise
enters as $Q \sigma \Delta W$, which is precisely the discrete increment
of a geometric Brownian motion (GBM) in value space, $dV = V \sigma dW$.
Fluctuations in value are thus modeled as proportional to value. This is
the natural model for network quantities: goodput jitter scales with
goodput, and delay variance scales with the queueing regime in which the
agent operates: a 1.5\,Mbps flow is not subject to the same absolute
jitter as a 100\,Mbps flow.

A third consideration concerns the symmetry between control and value.
Across the learning-based congestion control literature, the dominant
action-space design is the multiplicative scaling factor (rate or window
multipliers rather than additive
deltas~\cite{drinc,tcpdqn,ensemble}), precisely because congestion
dynamics are scale-invariant: the same relative adjustment is appropriate
at any operating point. The action space adopted in this work,
$\{\times 0.5, \ldots, \times 1.5\}$, follows this convention. SER-DQN
extends the same principle of proportionality one level deeper: if control
is multiplicative, the value dynamics induced by training should be
multiplicative as well, and the entropy-diffusion correction accordingly
enters the target as a gain on the action value rather than as a term
placed beside it.

The dynamics induced by the proposed operator are further analyzed. In its
deterministic tabular limit the operator is a quadratic bootstrap
whose fixed points are characterized explicitly: a stable attractor
compressing $|Q|$ below $1/(2\gamma)$, an unstable positive root, and a
divergence boundary beyond which targets self-amplify. A practical
consequence is a deliberate co-design: SER-DQN pairs the multiplicative
operator with a slow Polyak-averaged target network ($\tau = 0.005$
applied every 20 episodes), which constrains the product
$Q \cdot \Vsoft$ to evolve sufficiently slowly that the iterates remain
within the stable basin.

\subsection{Contributions}
\begin{enumerate}
\item \textbf{SER-DQN}, which is, to the best of the authors' knowledge,
  the first congestion-control controller to employ a multiplicative
  entropy-diffusion bootstrap, comprising a DDQN gain, an
  entropy-softened state value, and a value-scaled Brownian increment.
\item \textbf{A stability characterization} of the multiplicative
  operator, including its fixed points, stable basin $|Q|<1/(2\gamma)$,
  divergence boundary, and the co-adapted role of slow target-network
  updates.
\item \textbf{An ns-3/OpenGym implementation} on a three-flow dumbbell
  topology (an RL-controlled TCP flow, a TCP background flow, and a UDP
  background flow, sharing a 1.5\,Mbps bottleneck with a 20-packet
  DropTail queue) with a normalized four-dimensional state, five
  multiplicative rate actions, and a bounded normalized reward.
\item \textbf{A training-monitoring framework} (a six-panel dashboard
  with mean $\pm$ standard deviation bands, packet-loss tracking, and
  optional max-Q/action diagnostics) together with
  a defined ablation protocol isolating the contribution of each operator
  component against vanilla Double DQN and additive soft-Bellman variants.
\end{enumerate}

\subsection{Research Questions}
The investigation is organized around four research questions, each
addressed by a dedicated experiment in Section~\ref{sec:eval}.
\begin{itemize}
\item \textbf{RQ1: Classical-baseline performance.} Does a greedily
  evaluated SER-DQN policy improve throughput, round-trip time (RTT), and
  packet loss relative to heuristic controllers (New Reno, CUBIC) on a
  contended dumbbell topology? (Addressed in Section~\ref{sec:baseline}.)
\item \textbf{RQ2: Attribution.} Are the observed gains, if any,
  attributable to the multiplicative composition itself rather than to the
  entropy or noise components taken separately? (Addressed by the three-arm
  operator ablation of Section~\ref{sec:ablation}.)
\item \textbf{RQ3: Operator stability.} Does the quadratic bootstrap
  remain stable in practice: do the learned Q-values reside
  within the stable basin $|Q|<1/(2\gamma)$ characterized in
  Proposition~\ref{prop:stab}, and is that stability contingent upon the
  slow target-network update schedule? (Addressed by the cadence stress
  test of Section~\ref{sec:stress} with max-Q diagnostics.)
\item \textbf{RQ4: Adaptation dynamics.} How rapidly does SER-DQN
  re-converge to changed bottleneck capacity in comparison with heuristic
  baselines? (Addressed by the bandwidth step-change experiment of
  Section~\ref{sec:stress}.)
\end{itemize}

The remainder of the paper is organized as follows.
Section~\ref{sec:related} reviews background and related work.
Section~\ref{sec:method} presents the system model, the agent, and the
SER-DQN operator together with its analysis. Section~\ref{sec:eval}
specifies the experimental evaluation, including the pre-defined figure
set of Section~\ref{sec:figures}. Section~\ref{sec:limits} discusses
limitations, and Section~\ref{sec:conclusion} concludes.

\section{Background and Related Work}
\label{sec:related}

\subsection{TCP Congestion Control}
Congestion control has evolved since Jacobson introduced slow start and
the congestion window (cwnd) as safeguards against congestion
collapse~\cite{jacobson1988}. New Reno~\cite{newreno} remains the
reference loss-based additive-increase multiplicative-decrease (AIMD)
algorithm; its documented weaknesses include the attribution of all loss
to congestion and slow reaction on high-latency paths. CUBIC~\cite{cubic},
the long-standing Linux default, scales window growth with a cubic
function of the time elapsed since the most recent loss, but remains
loss-triggered and insensitive to delay signals. BBR~\cite{bbr} models
the bottleneck (bandwidth $\times$ round-trip time) rather than inferring
it from loss; however, its fixed probe windows mis-estimate bandwidth and
RTT whenever network conditions change faster than the window
sizes~\cite{scholz2018}. These limitations motivate learning-based
designs.

\subsection{Machine Learning and RL for Congestion Control}
Learning-based approaches treat congestion control as sequential decision
making. PCC~\cite{pcc} and Vivace~\cite{vivace} formulate it as online
utility maximization; QTCP~\cite{qtcp} applied tabular Q-learning to
window control; TCP-Drinc~\cite{drinc} employed DQN with a utility
function shaped by delay and loss; Jay et al.~\cite{jay2019} analyzed
deep RL for Internet congestion control and identified generalization and
fairness as the central open challenges; Aurora~\cite{jay2019} applied
policy-gradient RL with gated recurrent unit (GRU) policies over
normalized delay-gradient observations; and Orca~\cite{orca} hybridized a
learned policy with classical control loops to improve deployability.

The DQN lineage in particular has diversified along four branches.
\emph{Direct controllers} learn the window or rate policy end-to-end: a
DQN controller trained in ns-3/OpenGym was reported to match New Reno's
throughput ($+0.38\%$) while cutting RTT by $32.40\%$, and to reduce
RTT by $46.29\%$ against CUBIC at statistically comparable
throughput~\cite{aglamazlar2025}; TCP-Int targets wireless mesh networks with
gains of up to 81\% over classical variants~\cite{tcpint}; TCP-DQN
formulates the problem explicitly as a POMDP for
inter-supercomputing-center data migration over long fat networks, with a
state encoding tailored to that regime~\cite{tcpdqn}; and a deep-space
variant applies DRL to delay-tolerant networking~\cite{dtn2024}. \emph{Hybrid overlays}
retain the classical algorithm as a safety mechanism and learn
corrections above it: DQN-based NewReno and DQN-based CUBIC variants
modulate the growth and response of the underlying AIMD or cubic
machinery~\cite{kics2024,dqncubic}, and receiver-side designs combine
heuristic and reinforcement-learning components in pursuit of both low
latency and high throughput~\cite{jiang2025}. \emph{Ensembles} aggregate DQN, PPO,
DDPG, and TD3 with learned weights such that the weakness of one paradigm
in a given network regime is compensated by another~\cite{ensemble}.
Finally, \emph{framework and tuning layers} operate above the controller:
ASCRL~\cite{ascrl} allows applications to declare arbitrary objectives
(throughput, latency, jitter, or combinations thereof) over a
central-model/sub-model architecture with fast retraining, and Ketabi et
al.~\cite{ketabi2023} employ PPO to tune BBR's estimation windows
dynamically rather than replacing the protocol, achieving convergence 2.7
times faster than statically configured BBR under bandwidth changes.
The family also keeps widening beyond value-based DQN: transformer
sequence models now drive multipath congestion control on wireless
uplinks~\cite{zhang2026}, and Fair-Aurora~\cite{mbrice2026} compares
fairness strategies for RL-based congestion control in multi-flow
environments, taking up the fairness challenge flagged in the earliest
deep-RL analyses~\cite{jay2019}.
Multi-flow coordination (CoFlows~\cite{coflows}) and hierarchical
adaptive learning for datacenter and distributed-AI-training
traffic~\cite{tnsm2025} extend the family further, and open ns-3/OpenGym
implementations (TCP-RL~\cite{tcprl}, the ns3-gym rl-tcp
example~\cite{ns3gym}, and Aurora-style pipelines~\cite{jay2019}) render
the line reproducible. Surveys~\cite{jiang2021,wei2021} catalog this
design space.

A synthesis of this corpus reveals settled design conventions. \emph{State
spaces} are constructed from smoothed and minimum RTT, RTT gradients, ACK
inter-arrival statistics, cwnd and ssthresh, bytes in flight,
sliding-window loss ratios, and delivery-rate estimates: richer or poorer
subsets of a common signal set (the state adopted in this work,
Section~\ref{sec:state}, is a compact four-feature instance).
\emph{Action spaces} fall into three families: (a)~additive window
deltas, (b)~multiplicative scaling factors, and (c)~selection among
predefined growth or response modes. Family~(b) predominates, reflecting
the scale-invariance of congestion dynamics~\cite{drinc,tcpdqn,ensemble}.
\emph{Reward functions} follow the pattern
$\alpha\log(\text{throughput}) - \beta\,\text{delay} -
\gamma\,\text{loss} - \delta\,\text{queue-bloat}$, with the strongest
designs normalizing throughput by the estimated bottleneck capacity to
achieve scale invariance, the convention adopted by the reward of
Section~\ref{sec:reward}. \emph{Evaluation} standardizes on goodput, mean
and 95th-percentile RTT, loss rate, Jain's fairness index, convergence
speed following bandwidth shifts, and link utilization under fluctuating
cross-traffic. Two challenges recur throughout the corpus:
generalization of policies trained under limited scenarios~\cite{jay2019},
and safe coexistence with incumbent stacks (CUBIC, BBR) at shared
bottlenecks~\cite{wei2021}.

A property that does not vary across the corpus, and that (to the best of
the authors' knowledge, has not been questioned), is the training target
itself. Every value-based controller enumerated above, from tabular QTCP
through the ensemble members, bootstraps with the standard deterministic
Bellman backup; even the entropy-regularized objectives (SAC within
ASCRL~\cite{ascrl}) treat entropy at the objective level while leaving the
backup additive. New evaluation and analysis toolkits (adversarial
stress-testing of learned and classical controllers~\cite{chen2026} and
symbolic-property analysis of DRL network
agents~\cite{zangooei2026}) strengthen external scrutiny of deployed
policies, but they probe the trained agent from the outside and leave
the learning update itself unexamined. No prior controller models
value-space uncertainty within the target, and none analyzes the
stability of the update it deploys.

\subsection{DQN, Double DQN, and Entropy-Regularized RL}
DQN~\cite{mnih2013,mnih2015} stabilized off-policy Q-learning through
experience replay and a target network; Double DQN~\cite{ddqn} decoupled
action selection from evaluation to mitigate overestimation. Entropy
regularization enters through soft Q-learning and Soft Actor-Critic
(SAC)~\cite{sql2017,sac2018}, which replace the maximum with a logsumexp
(softmax) value and augment the objective with an entropy term, a
mechanism credited with improving exploration and robustness in noisy
environments: an entropy-regularized agent does not collapse onto a
single, possibly suboptimal strategy while several remain viable. Noise,
where it has been introduced at all, has been injected at two sites:
TD3~\cite{td3} perturbs the target \emph{action} to smooth the policy,
and NoisyNets~\cite{noisynet} perturb the \emph{network parameters} to
effect exploration.

SER-DQN departs from standard soft Q-learning in two respects: the soft
value is composed multiplicatively with the DDQN action value rather than
replacing the maximum, and a value-scaled Brownian term forms part of the
target itself. The result is a \emph{stochastic target value}: maximum
entropy reinforcement learning and value-space diffusion fused into a
single bootstrap rather than stacked as separate objective and noise
terms. The resulting mechanism is a \emph{value-space regularizer}, the third injection site. Whereas the entropy of soft Q-learning addresses
policy (epistemic) uncertainty and the perturbations of TD3 smooth what
the agent \emph{does}, value-space noise smooths what the agent
\emph{believes} about a jittering environment: it models the aleatoric
component directly, biasing the network toward smeared, averaged value
estimates rather than sharp peaks and thereby counteracting the
overconfidence that hard maximization induces over unstable, partially
observed network states.

\subsection{Research Gap}
Table~\ref{tab:landscape} places these systems side by side. Existing
learning-based congestion controllers import DQN, SAC, or PPO updates
unchanged, which leaves three gaps that SER-DQN addresses jointly:
\begin{enumerate}
\item \textbf{Uncertainty is not handled within the backup.} Entropy,
  where present, operates at the objective level (SAC within
  ASCRL~\cite{ascrl}); noise, where present, operates on
  actions~\cite{td3} or parameters (NoisyNets). No prior controller
  couples policy-width regularization and environmental noise within the
  target value itself, and none does so through a single multiplicative
  composition rather than by stacking additive terms.
\item \textbf{Additive noise mismatches proportional jitter.} No prior
  controller models the network's multiplicative jitter structure in
  value space, despite the field's own action spaces being predominantly
  multiplicative for precisely this scale-invariance reason
  (Section~\ref{sec:related}).
\item \textbf{Modified operators are deployed without audit.} None of the
  works cited above analyzes the stability of the update rule it deploys.
  SER-DQN characterizes its operator's fixed points, stable basin, and
  divergence boundary (Proposition~\ref{prop:stab}) and pairs the
  operator with a co-adapted update schedule.
\end{enumerate}

\begin{table}[t]
\caption{Learning-based congestion control: learners, targets, and
  uncertainty handling.}
\label{tab:landscape}
\centering
\footnotesize
\setlength{\tabcolsep}{4pt}
\begin{tabular}{@{}l p{2.9cm} p{3.3cm} p{4.5cm}@{}}
\toprule
\textbf{Approach} & \textbf{Core learner} & \textbf{Backup / target} &
\textbf{Value-uncertainty handling} \\
\midrule
QTCP~\cite{qtcp} & tabular Q-learning & standard Bellman & none \\
TCP-Drinc~\cite{drinc} & DQN & standard Bellman & none \\
DRL-TCP~\cite{aglamazlar2025} & DQN & standard Bellman & none \\
TCP-DQN~\cite{tcpdqn} & DQN (POMDP) & standard Bellman & tailored state
encoding only \\
DQN-hybrids~\cite{kics2024,dqncubic} & DQN over NewReno/CUBIC & standard
Bellman & none \\
Ensemble DRL~\cite{ensemble} & DQN, PPO, DDPG, TD3 & standard, per learner &
learner diversity only \\
Aurora~\cite{jay2019} & policy gradient (GRU) & n/a (on-policy) &
observation normalization \\
Orca~\cite{orca} & RL + classical loop & standard & none \\
ASCRL~\cite{ascrl} & SAC & soft Bellman & objective-level entropy only \\
PPO-BBR~\cite{ketabi2023} & PPO (parameter tuning) & clipped surrogate &
none \\
\textbf{SER-DQN (this paper)} & \textbf{Double DQN} &
\textbf{multiplicative soft-diffusion (Eq.~\ref{eq:ser})} &
\textbf{entropy gain + GBM value-scaled noise, stability-analyzed} \\
\bottomrule
\end{tabular}
\end{table}

\section{System Model and SER-DQN Methodology}
\label{sec:method}

\subsection{Overview}
Congestion control is formulated as a Markov decision process (MDP)
$(S, A, P, R, \gamma)$. The agent interacts with an ns-3 simulation
through the OpenGym interface~\cite{ns3,ns3gym}: at every environment
step (100\,ms of simulated time) it observes a normalized network state,
selects a multiplicative rate action, and receives a bounded reward. The
learning agent is a Double DQN whose training target is the SER operator.
Training episodes comprise 500 steps (50\,s of simulated time).

\subsection{Network Topology and Simulation Setup}
\begin{figure}[t]
\centering
\includegraphics[width=0.5\textwidth]{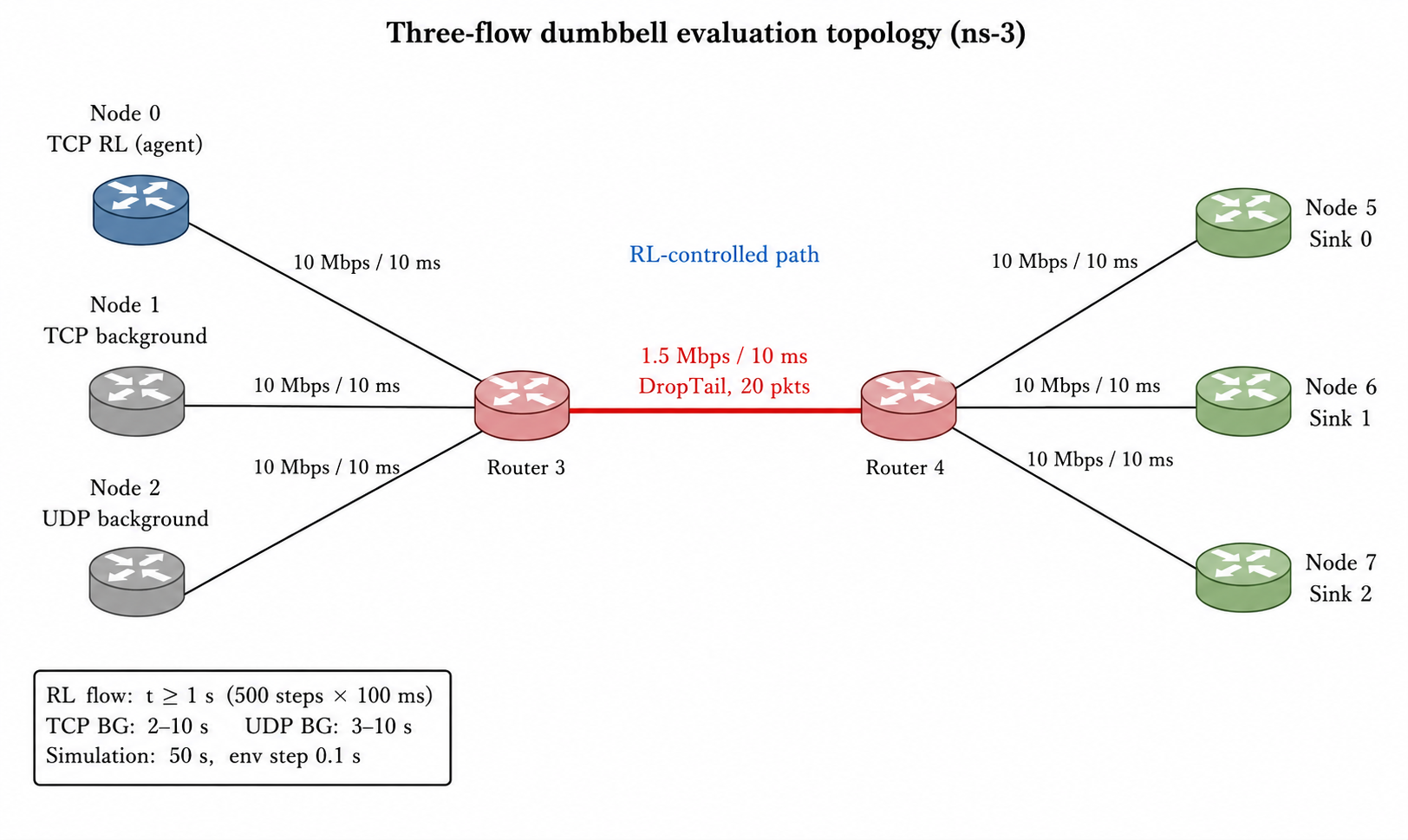}
\caption{Three-flow dumbbell evaluation topology: senders (RL-controlled
TCP, TCP background, UDP background) $\rightarrow$ router $\rightarrow$
1.5\,Mbps/10\,ms bottleneck with 20-packet DropTail queue $\rightarrow$
router $\rightarrow$ sinks.}
\label{fig:topology}
\end{figure}

The evaluation employs the dumbbell topology of Fig.~\ref{fig:topology},
implemented in ns-3.40.
\begin{itemize}
\item \textbf{RL flow (node 0 $\rightarrow$ 5):} a TCP flow whose
  application sending rate is controlled by the agent; cwnd and RTT are
  traced from the socket.
\item \textbf{TCP background (node 1 $\rightarrow$ 6):} a competing TCP
  flow active during seconds 2--10 of each episode.
\item \textbf{UDP background (node 2 $\rightarrow$ 7):} a competing UDP
  flow active during seconds 3--10.
\item \textbf{Links:} all access links operate at 10\,Mbps with 10\,ms
  delay; the bottleneck operates at 1.5\,Mbps with 10\,ms delay and a
  20-packet DropTail queue. Losses are counted through a drop tracer on
  the bottleneck queue, and throughput is measured at the sink of the RL
  flow.
\end{itemize}
The background traffic generates contention and transient queue dynamics
over a shared bottleneck, the canonical setting in which heuristic
controllers exhibit misadaptation~\cite{aglamazlar2025,jay2019}.

\subsection{State Space}
\label{sec:state}
The observation is a four-dimensional vector normalized to $[0,1]$
(Table~\ref{tab:state}):
\begin{table}[t]
\centering
\footnotesize
\setlength{\tabcolsep}{3pt}
\caption{Observation vector of the SER-DQN agent. Each feature is
normalized to $[0,1]$ by fixed ceilings tied to the evaluation
topology.}
\label{tab:state}
\begin{tabular}{@{}cl p{2.85cm} p{2.45cm}@{}}
\toprule
\# & \textbf{Feature} & \textbf{Normalization} & \textbf{Interpretation} \\
\midrule
1 & cwnd & $\min(1,\ \mathrm{cwnd}/2{\times}10^{6})$ & sender congestion
window (bytes) \\
2 & RTT & $\min(1,\ \mathrm{RTT}/0.1\,\mathrm{s})$ & smoothed round-trip
time \\
3 & throughput & $\min(1,\ \mathrm{thr}/5{\times}10^{6})$ & goodput (bps)
at the sink over the last step \\
4 & loss & $\min(1,\ \mathrm{loss}/100)$ & bottleneck drops in the last
step \\
\bottomrule
\end{tabular}
\end{table}

\subsection{Action Space}
Five discrete actions apply multiplicative factors to the sending rate of
the RL flow: $\{\times 0.5, \times 0.75, \times 1.0, \times 1.25,
\times 1.5\}$, with the resulting rate clamped to
$[100\,\mathrm{kbps}, 10\,\mathrm{Mbps}]$. This is family~(b) of
the three action-space conventions surveyed in
Section~\ref{sec:related} (additive deltas, multiplicative factors,
growth-mode selection), the predominant family, and the one whose
scale-invariance rationale the SER target mirrors in value space
(Section~\ref{sec:intro}). Multiplicative (proportional) control accords
with the scale-invariant structure of congestion dynamics: the same
relative change is appropriate at any operating point.

\subsection{Reward Function}
\label{sec:reward}
The reward (Eq.~\ref{eq:reward}) balances utilization against delay and
loss, normalized to the bottleneck so that the signal is scale-free:
\begin{equation}
  r = \bigl( \mathrm{thr}_{\mathrm{norm}} - 0.7 \bigr)
      - 0.5 \cdot \mathrm{rtt}_{\mathrm{excess}}
      - 0.5 \cdot \mathrm{loss},
  \label{eq:reward}
\end{equation}
where $\mathrm{thr}_{\mathrm{norm}} = \min(\mathrm{thr} /
1.5\,\mathrm{Mbps},\, 1)$;
$\mathrm{rtt}_{\mathrm{excess}} = \max\bigl(0, (\mathrm{RTT} -
25\,\mathrm{ms}) / 100\,\mathrm{ms}\bigr)$ penalizes only delay exceeding
the propagation floor; and loss counts bottleneck drops in the current
step (and is then reset). The reward is clipped to $[-5, +2]$. The
$-0.7$ throughput offset shapes the reward gradient such that idling at
low utilization is penalized while saturating the bottleneck without
queue excess is the attractor. The design instantiates the reward
pattern $\alpha\log(\text{throughput}) - \beta\,\text{delay} -
\gamma\,\text{loss} - \delta\,\text{bloat}$ synthesized from the corpus in
Section~\ref{sec:related}, with capacity-relative normalization for scale
invariance and clipping to maintain targets within the range tolerated by
DQN optimization. (Two earlier reward formulations, linear in Mbps and
logarithmic-ratio, were ablated during development; see
Section~\ref{sec:ablation}.)

\subsection{Agent Architecture}
\begin{itemize}
\item Q-network: multilayer perceptron $4 \rightarrow 128 \rightarrow 128
  \rightarrow 128 \rightarrow 5$ (ReLU activations).
\item Experience replay: capacity $10^{4}$, batch size 64.
\item Optimization: Adam (learning rate $5 \times 10^{-4}$), Huber
  (SmoothL1) loss, gradient-norm clipping at 1.0.
\item Exploration: $\varepsilon$-greedy, with $\varepsilon$ decaying
  multiplicatively from 1.0 to 0.01 at a rate of 0.988 per episode
  ($\varepsilon \approx 0.05$ at episode 250).
\item Target network: Polyak (soft) updates,
  $\theta^{-} \leftarrow \tau\theta + (1-\tau)\theta^{-}$ with
  $\tau = 0.005$, applied every 20 episodes. These updates are infrequent
  by design, not by oversight (see Section~\ref{sec:stability}).
\item Discount factor $\gamma = 0.95$ (effective horizon $\approx$ 20
  steps, i.e., 2\,s of network time).
\end{itemize}

\subsection{The SER-DQN Target Operator}
\label{sec:operator}
\begin{figure}[t]
\centering
\includegraphics[width=0.6\textwidth]{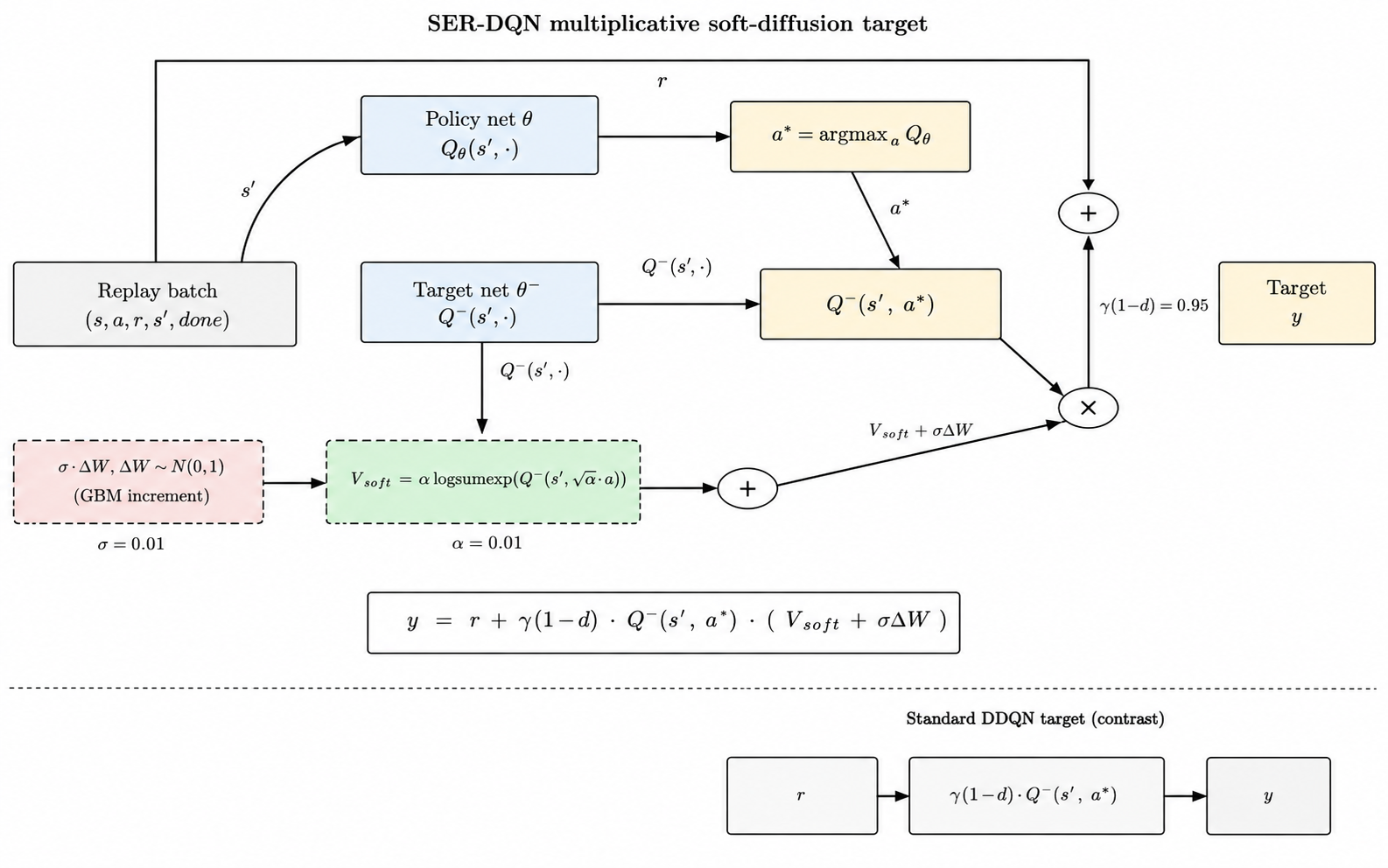} 
\caption{Signal-flow diagram of the SER-DQN target computation
(Eq.~\ref{eq:ser}): the policy network selects $a^{*}$; the target network
provides $\Qt(s',a^{*})$ and the full successor action-value vector; the
logsumexp block produces $\Vsoft$; the GBM increment $\sigma \Delta W$ is
composed multiplicatively. Parameters $(\alpha, \sigma, \gamma)$ are
annotated; an inset contrasts the standard DDQN target.}
\label{fig:operator}
\end{figure}

The core contribution of this work is the training target. For a sampled
transition $(s, a, r, s', \mathrm{done})$, with
$a^{*} = \arg\max_a Q_{\theta}(s', a)$ selected by the \emph{policy}
network (Double-DQN decoupling), the SER target is
\begin{equation}
  y = r + \gamma(1-\mathrm{done}) \cdot \Qt(s', a^{*}) \cdot
      \bigl( \Vsoft(s') + \sigma\,\Delta W \bigr)
  \label{eq:ser}
\end{equation}
\begin{equation}
  \Vsoft(s') = \alpha \cdot \logsumexp\!\bigl( \Qt(s', \cdot) / \alpha
  \bigr)
  \label{eq:vsoft}
\end{equation}
\begin{equation}
  \Delta W \sim \mathcal{N}(0, 1), \qquad
  \alpha = 0.01, \qquad \sigma = 0.01 .
  \label{eq:params}
\end{equation}
Three mechanisms compose the operator (Fig.~\ref{fig:operator}):
\begin{enumerate}
\item \textbf{DDQN gain ($\Qt(s', a^{*})$).} The action value multiplies
  the entire correction term. Actions leading to low-value successor
  states contribute little bootstrap mass irrespective of the soft value,
  and the overestimation associated with vanilla double bootstrapping is
  attenuated by the decoupled action selection.
\item \textbf{Entropy-softened value ($\Vsoft$).} The logsumexp of
  Eq.~\ref{eq:vsoft} aggregates all action values smoothly, weighting
  near-optimal actions.
  As $\alpha \rightarrow 0$, $\Vsoft \rightarrow \max_a \Qt(s', a)$; for
  finite $\alpha$ it equals the soft value of maximum-entropy
  RL~\cite{sql2017,sac2018}. Within the product, $\Vsoft$ operates as a
  \emph{state-conditional gain}: states with broad, multimodal
  action-value profiles bootstrap differently from states with a single
  dominant action, discouraging premature commitment to brittle window
  strategies.
\item \textbf{Value-scaled Brownian diffusion ($\sigma \Delta W$).}
  Because the increment of Eq.~\ref{eq:params} is multiplied by
  $\Qt(s', a^{*})$, the noise
  entering the target is $Q \sigma \Delta W$, the discrete-time increment
  of a geometric Brownian motion in value space ($dV = V \sigma dW$).
  This encodes proportional (heteroscedastic) environmental uncertainty:
  the more valuable the successor state, the greater the uncertainty
  attributed to its contribution. Conditional on $\Qt$, the increment is
  zero-mean; the term therefore regularizes without biasing the fixed
  point in the tabular limit. Its effect is variance injection that
  smooths value estimates (analogous to label noise as a
  regularizer) rather than a worst-case robustness mechanism.
\end{enumerate}

\subsection{Stability Analysis of the Multiplicative Operator}
\label{sec:stability}
\begin{figure}[t]
\centering
\includegraphics[width=0.75\textwidth]{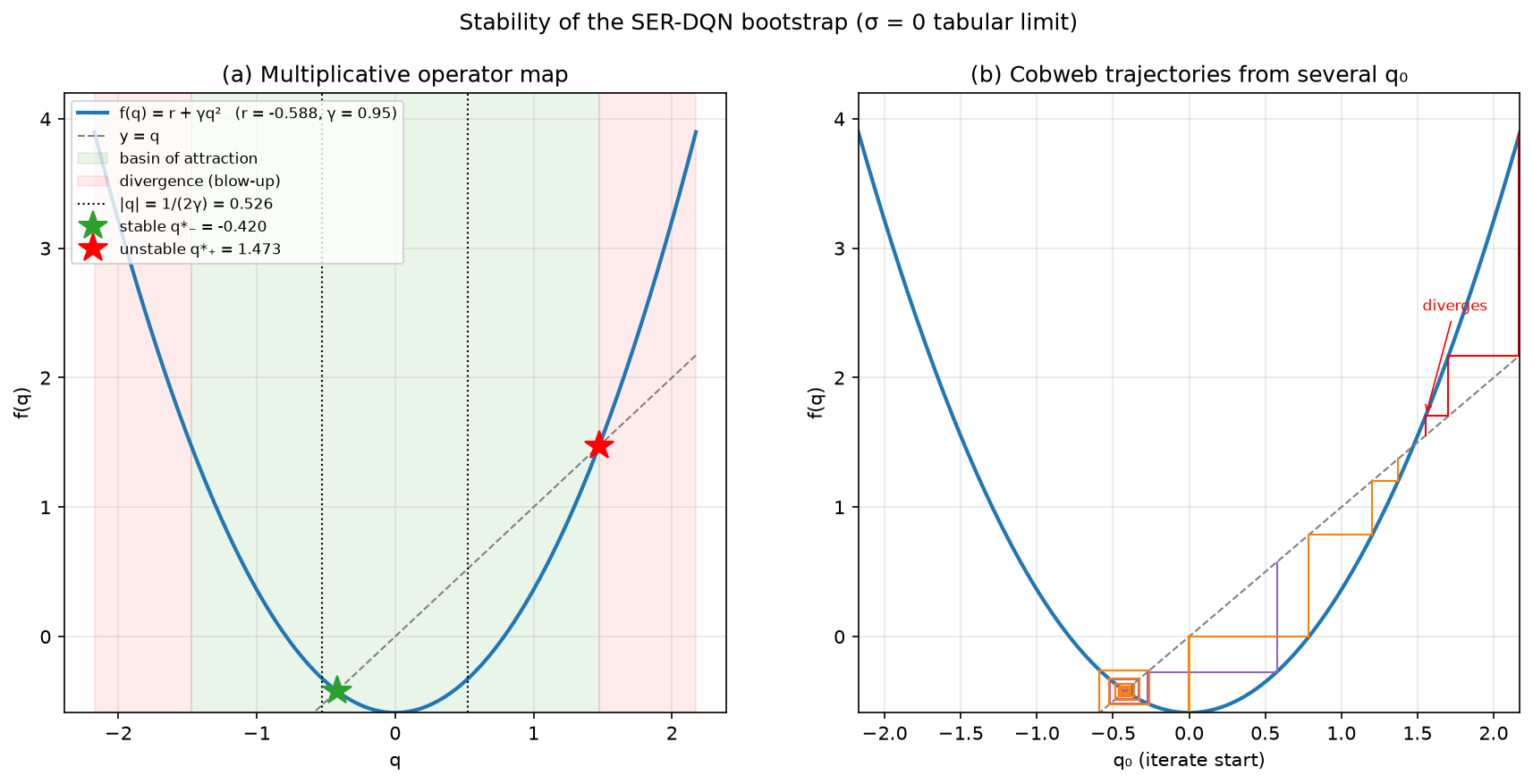} 
\caption{Stability of the SER-DQN bootstrap ($\sigma = 0$ tabular limit).
(a)~The map $f(q) = r + \gamma q^{2}$ with the stable fixed point, the
unstable root, the shaded stable basin $|q| < 1/(2\gamma)$, and the
divergence region beyond the unstable root, using per-step reward
statistics measured from training logs. (b)~Iterate (cobweb) trajectories
from several initial $q_{0}$, illustrating convergence and divergence past
the boundary.}
\label{fig:stability}
\end{figure}

Unlike the standard Bellman backup, which is a contraction in the sup
norm, Eq.~\ref{eq:ser} with $\sigma = 0$ induces a quadratic bootstrap,
visualized in Fig.~\ref{fig:stability}.
Consider the tabular self-loop reduction in which all actions at the
successor share the value $q$ (so that $\Vsoft \approx q + \alpha
\ln|\mathcal{A}|$):
\begin{equation}
  y = r + \gamma \cdot q \cdot \bigl( q + \alpha \ln|\mathcal{A}| \bigr)
      \approx r + \gamma q^{2} \quad \text{for small } \alpha .
  \label{eq:tabular}
\end{equation}

\begin{proposition}[fixed points and basin]
\label{prop:stab}
For $\gamma = 0.95$ and per-step rewards $r \in [-0.7-\varepsilon,\,
0.3]$, the map $f(q) = r + \gamma q^{2}$ of Eq.~\ref{eq:tabular}
possesses two real roots when
$r < 0$: a stable fixed point $q^{*}_{-} \in (-1/(2\gamma),\, 0)$ and an
unstable root $q^{*}_{+} > 1/(2\gamma)$. Iterates converge to
$q^{*}_{-}$ if and only if $|q_{0}| < q^{*}_{+}$, with
$|q^{*}_{-}| \approx |r|$ for small $|r|$; iterates exceeding $q^{*}_{+}$
diverge super-exponentially (the divergence, or blow-up, boundary).
\end{proposition}

\begin{proof}[Proof sketch]
$f'(q) = 2\gamma q$; hence $|f'(q^{*})| < 1$ if and only if
$|q^{*}| < 1/(2\gamma) \approx 0.526$.
\end{proof}

Three consequences follow:
\begin{enumerate}
\item \textbf{Value compression.} Q magnitudes relax to
  $\mathcal{O}(r)$, small, stable numbers. This is consistent with the
  training observations reported in Section~\ref{sec:training}: small,
  slowly declining Huber losses and bounded Q profiles, in contrast to
  the value drift frequently observed in standard DQN.
\item \textbf{Ranking, not magnitude, carries policy information.}
  Absolute Q loses return semantics under the quadratic map; the policy
  employs the argmax ordering. All performance claims in this paper are
  accordingly based on \emph{policy} metrics (throughput, RTT, and loss
  at $\varepsilon = 0$), never on Q magnitudes or training loss.
\item \textbf{Divergence boundary.} Should $|Q|$ cross approximately
  $1/(2\gamma)$, the targets self-amplify. The safeguard in SER-DQN is
  structural: the slow target network (Section~\ref{sec:method}) moves
  the product $\Qt \cdot \Vsoft$ by at most a fraction $\tau = 0.5\%$ per
  20 episodes, so that the iterates track the stable attractor. The
  multiplicative operator and the slow update schedule are therefore
  co-adapted. Removing the structural safeguard (running per-step soft
  updates) is probed empirically in Section~\ref{sec:stress}. Gradient
  clipping and the Huber loss provide
  second-line protection.
\end{enumerate}

\subsection{Training Procedure}
Algorithm~\ref{alg:serdqn} summarizes one training episode; the target
network is softly updated every 20 episodes and $\varepsilon$ is decayed
per episode.

\begin{algorithm}[t]
\caption{SER-DQN training (one episode)}
\label{alg:serdqn}
\begin{algorithmic}[1]
\STATE $s \leftarrow \mathrm{env.reset}()$
\FOR{$t = 1 \ldots 500$}
  \STATE $a \leftarrow \varepsilon\text{-greedy}\bigl(\arg\max_a
    Q_{\theta}(s, a)\bigr)$ \COMMENT{multipliers $\{\times 0.5, \ldots,
    \times 1.5\}$}
  \STATE $s', r, \mathrm{done}, \mathrm{info} \leftarrow
    \mathrm{env.step}(a)$ \COMMENT{ns-3 via OpenGym, $\Delta t = 100$\,ms}
  \STATE $\mathrm{replay} \leftarrow \mathrm{replay} \cup
    \{(s, a, r, s', \mathrm{done})\}$
  \IF{$|\mathrm{replay}| \geq 64$}
    \STATE sample batch $\mathcal{B}$ (64)
    \FOR{$(s, a, r, s', d) \in \mathcal{B}$}
      \STATE $a^{*} \leftarrow \arg\max_a Q_{\theta}(s', a)$
        \COMMENT{Double DQN selection}
      \STATE $\Vsoft \leftarrow \alpha \cdot \logsumexp\bigl(\Qt(s',
        \cdot)/\alpha\bigr)$
      \STATE $y \leftarrow r + \gamma(1-d)\,\Qt(s',a^{*})\,
        \bigl(\Vsoft + \sigma\,\mathrm{randn}()\bigr)$
    \ENDFOR
    \STATE $\mathrm{loss} \leftarrow \mathrm{Huber}\bigl(Q_{\theta}(s,a)
      - y\bigr)$ \COMMENT{over batch}
    \STATE Adam step on $\theta$; clip grad-norm 1.0
  \ENDIF
  \STATE $s \leftarrow s'$
  \IF{$\mathrm{done}$} \STATE \textbf{break} \ENDIF
\ENDFOR
\STATE $\varepsilon \leftarrow \max(0.01,\; 0.988\,\varepsilon)$
\IF{episode $\bmod$ 20 $= 0$}
  \STATE $\theta^{-} \leftarrow 0.005\,\theta + 0.995\,\theta^{-}$
    \COMMENT{slow Polyak update}
\ENDIF
\end{algorithmic}
\end{algorithm}

\section{Experimental Evaluation}
\label{sec:eval}

\subsection{Setup, Metrics, and Monitoring}
All experiments are conducted on ns-3.40 with the OpenGym
module~\cite{ns3,ns3gym}; the agent is implemented in PyTorch. All
simulations and training run on a single server provisioned on
CloudLab~\cite{cloudlab} (Ubuntu 24.04 LTS; Cisco UCS C220 M4 with an
Intel Xeon E5-2630 v3, 32 hardware threads at 3.2\,GHz, 128\,GB of
RAM). Evaluation
metrics follow the conventions of the learning-based congestion control
literature~\cite{qtcp,drinc,aglamazlar2025,ascrl,ketabi2023}:
average and 95th-percentile RTT, goodput relative to bottleneck capacity,
packet-loss rate, convergence speed following bandwidth change, and, for
multi-flow experiments, Jain's fairness index. All \emph{performance}
evaluations are conducted greedily ($\varepsilon = 0$) on held-out
simulation seeds; training-time rewards are reported separately and are
never employed as performance claims (Section~\ref{sec:stability}).

Training is instrumented by a monitoring framework that renders a
six-panel dashboard per run: episode rewards with rolling mean $\pm$
standard deviation band and best-episode annotation, training loss (with
the zero-loss warm-up masked), $\varepsilon$, throughput,
RTT (ms), and cwnd, with optional max-Q
trend and action-distribution panels used to verify basin residence
(Section~\ref{sec:stability}).

\subsection{Figure Specification and Visualization Conventions}
\label{sec:figures}
\begin{figure}[t]
\centering
\includegraphics[width=0.85\textwidth]{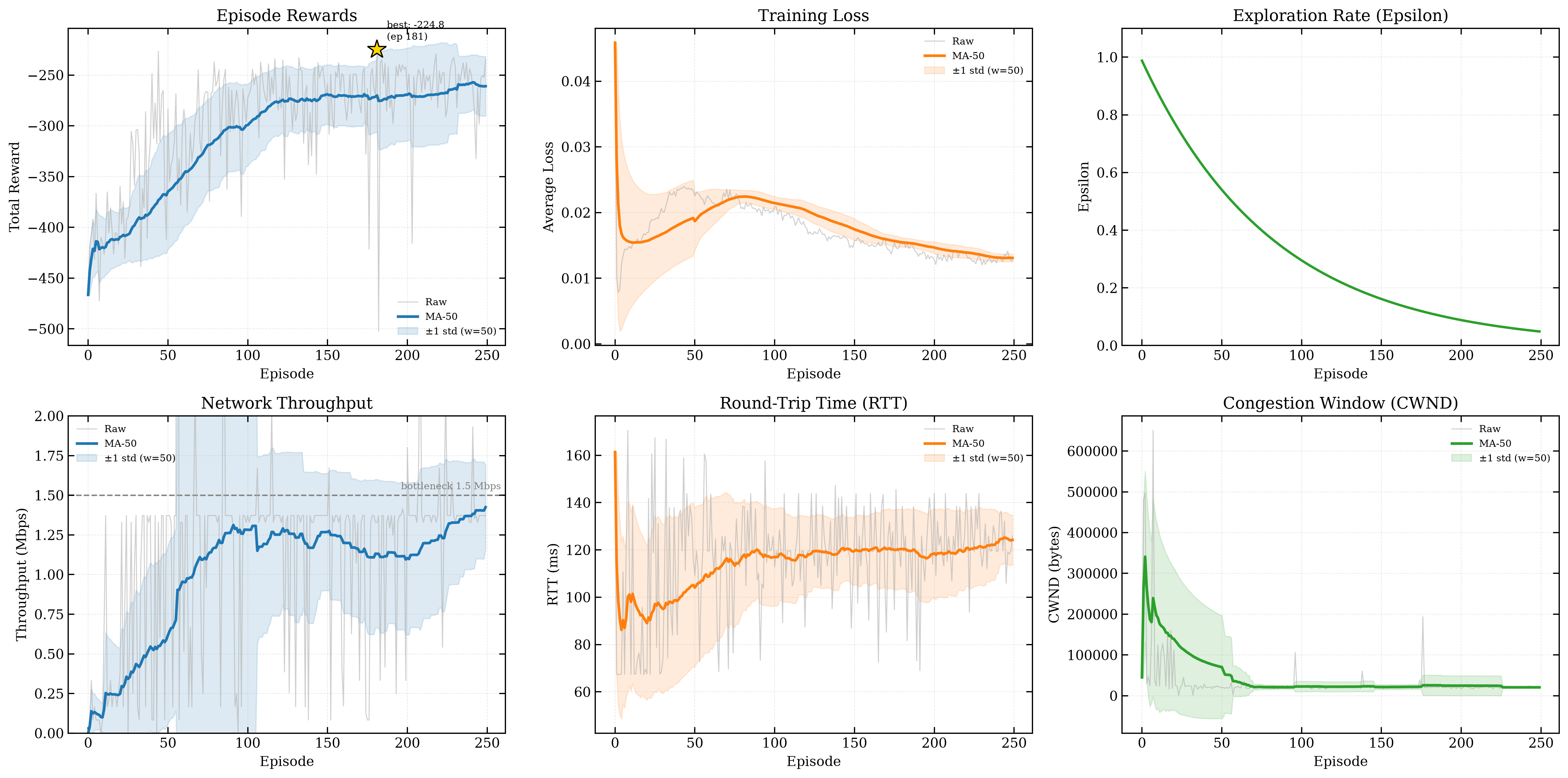} 
\caption{Training dashboard: episode rewards (MA $\pm$ std band,
best-episode annotation), training loss (log-scale, zero-loss warm-up
masked), $\varepsilon$ decay, throughput (0--2\,Mbps view; the dashed
line marks the 1.5\,Mbps bottleneck), RTT, and cwnd.}
\label{fig:dashboard}
\end{figure}

\begin{figure}[t]
\centering
\includegraphics[width=0.7\textwidth]{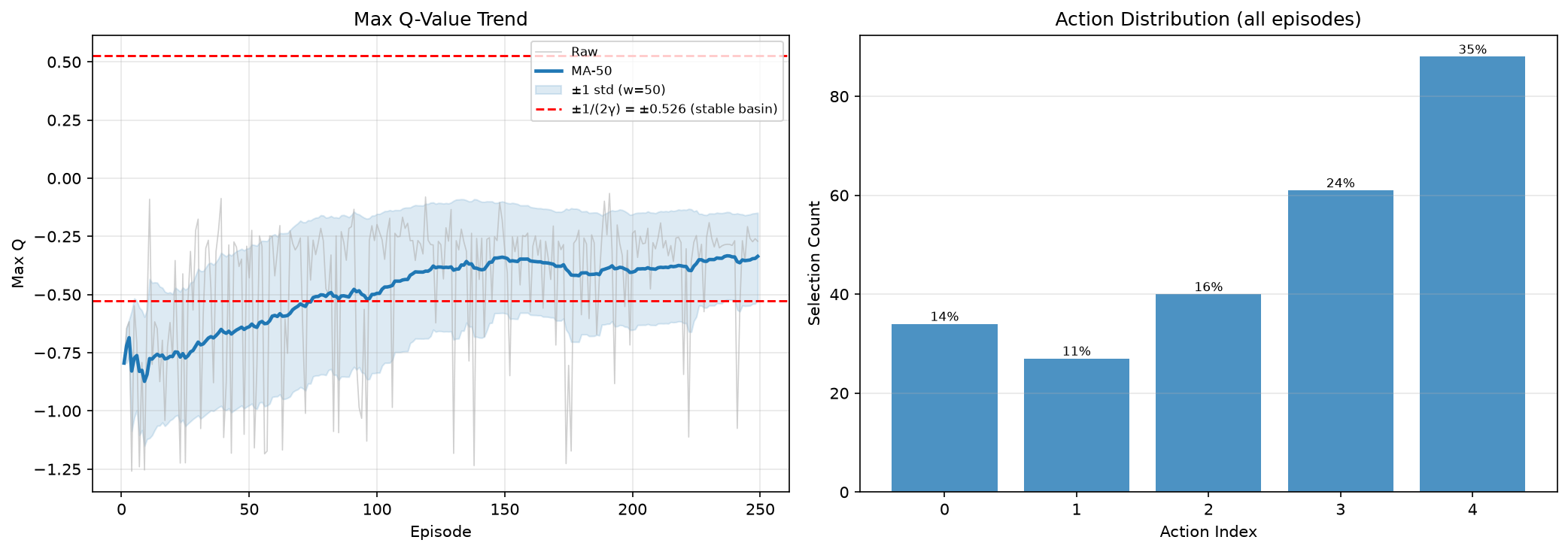} 
\caption{Learning diagnostics: (a)~max-Q trend with the stable-basin
bounds $\pm 1/(2\gamma)$; (b)~action-selection distribution across all
episodes.}
\label{fig:diagnostics}
\end{figure}

\begin{figure}[t]
\centering
\includegraphics[width=0.6\textwidth]{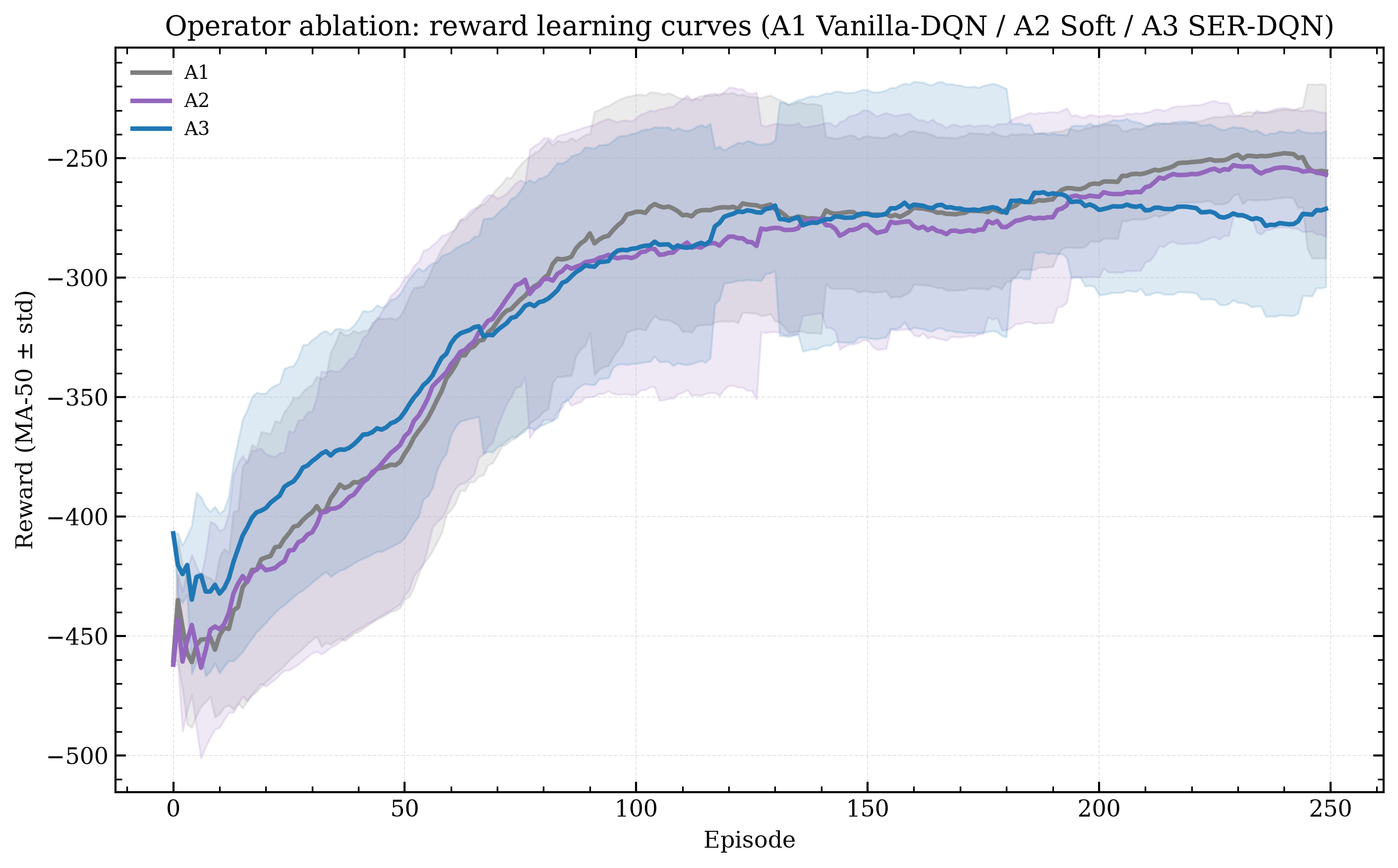} 
\caption{Operator ablation: training reward curves (MA-50 $\pm$ std)
for arms A1 (vanilla DDQN), A2 (additive soft-diffusion), and A3
(SER-DQN, full); greedy-evaluation KPIs are tabulated in
Table~\ref{tab:armkpi}.}
\label{fig:ablation}
\end{figure}

The visual evidence is specified prior to generation such that each
figure maps to a research question; this pre-specification serves both
methodological transparency and reproducibility. Performance figures
employ greedy ($\varepsilon = 0$) traces exclusively; training figures
derive from the monitoring framework of Section~\ref{sec:eval}. The
following conventions apply throughout: rolling means with $\pm$1
standard-deviation shaded bands, RTT reported in milliseconds, a
colorblind-safe palette, one consistent color per method or arm across all
figures, and a metadata box (episodes, window, seeds) on training
dashboards. Figures~\ref{fig:dashboard}--\ref{fig:bandwidth} are specified
as follows.

\textbf{Fig.~\ref{fig:dashboard} (training dashboard;
Section~\ref{sec:training}).} The $2 \times 3$ monitoring grid: episode
rewards (moving average with standard-deviation band, best-episode
annotation), training loss (log-scale ordinate, zero-loss warm-up
masked), $\varepsilon$ decay, throughput (0--2\,Mbps
view around the 1.5\,Mbps bottleneck; early saturation bursts beyond it
are cropped), RTT, and cwnd. Purpose:
training health and value compression.

\textbf{Fig.~\ref{fig:diagnostics} (learning diagnostics; RQ3).}
(a)~Max-Q trend across episodes with horizontal reference lines at
$\pm 1/(2\gamma)$, providing direct visual evidence of basin residence or
boundary approach. (b)~Action-selection distribution with per-action
shares, read against the $\varepsilon$ schedule. Purpose: RQ3 evidence
and behavioral analysis.

\textbf{Fig.~\ref{fig:baseline-ts} (baseline time-series comparison;
Section~\ref{sec:baseline}, RQ1).} Three stacked, time-aligned
panels (throughput, RTT, and sending rate/cwnd) over one greedy
evaluation episode, with one color per method. Purpose: qualitative
comparison of queue discipline, ramp shape, and reaction to
background-traffic onset.

\textbf{Fig.~\ref{fig:baseline-summary} (baseline summary statistics;
Section~\ref{sec:baseline}, RQ1).} (a)~Grouped bars (mean $\pm$ standard
deviation over seeds) for goodput utilization, mean and 95th-percentile
RTT, and loss rate per controller. (b)~Empirical cumulative distribution
function (CDF) of per-step throughput per controller. Purpose: the
principal quantitative comparison.

\textbf{Fig.~\ref{fig:ablation} (operator ablation;
Section~\ref{sec:ablation}, RQ2).} Training reward curves for arms
A1--A3 on shared axes (MA-50 $\pm$ std), comparing learning speed,
final performance, and stability; the per-seed greedy KPIs are
tabulated in Table~\ref{tab:armkpi}. Purpose: attribution of gains to
the multiplicative soft-diffusion composition.

\textbf{Fig.~\ref{fig:cadence} (update-cadence stress test;
Section~\ref{sec:stress}, RQ3).} Max-Q trajectories under the co-adapted
slow schedule versus per-step soft updates, with the $\pm 1/(2\gamma)$
basin bounds drawn and a companion loss panel. Purpose: verification that
operator stability is contingent on the slow target schedule.

\textbf{Fig.~\ref{fig:bandwidth} (bandwidth step-change adaptation;
Section~\ref{sec:stress}, RQ4).} Throughput versus time with the capacity
staircase overlaid ($1.5 \rightarrow 1.0 \rightarrow 4.0 \rightarrow
1.0$\,Mbps), one line per method, with vertical markers and
re-convergence delays annotated and the RTT response as an inset.
Purpose: adaptation speed relative to heuristic baselines.

\subsection{Training Dynamics (Preliminary)}
\label{sec:training}
A 250-episode run on the topology of Section~\ref{sec:method} exhibits
the following: (i)~episode reward improves from a noisy baseline to a
stable regime with diminishing variance as $\varepsilon$ decays;
(ii)~throughput converges to approximately 1.3\,Mbps against the
1.5\,Mbps bottleneck ($\approx$ 87\% utilization) with RTT of 120--140\,ms,
indicating operation with sustained queue occupancy (the delay term of
the reward has not yet become dominant); (iii)~training loss is small and
monotonically declining, consistent with the value compression predicted
by Proposition~\ref{prop:stab}; and (iv)~packet loss is near zero
following the early exploration phase.

\subsection{Baseline Comparison}
\label{sec:baseline}
\begin{figure}[t]
\centering
\includegraphics[width=0.65\textwidth]{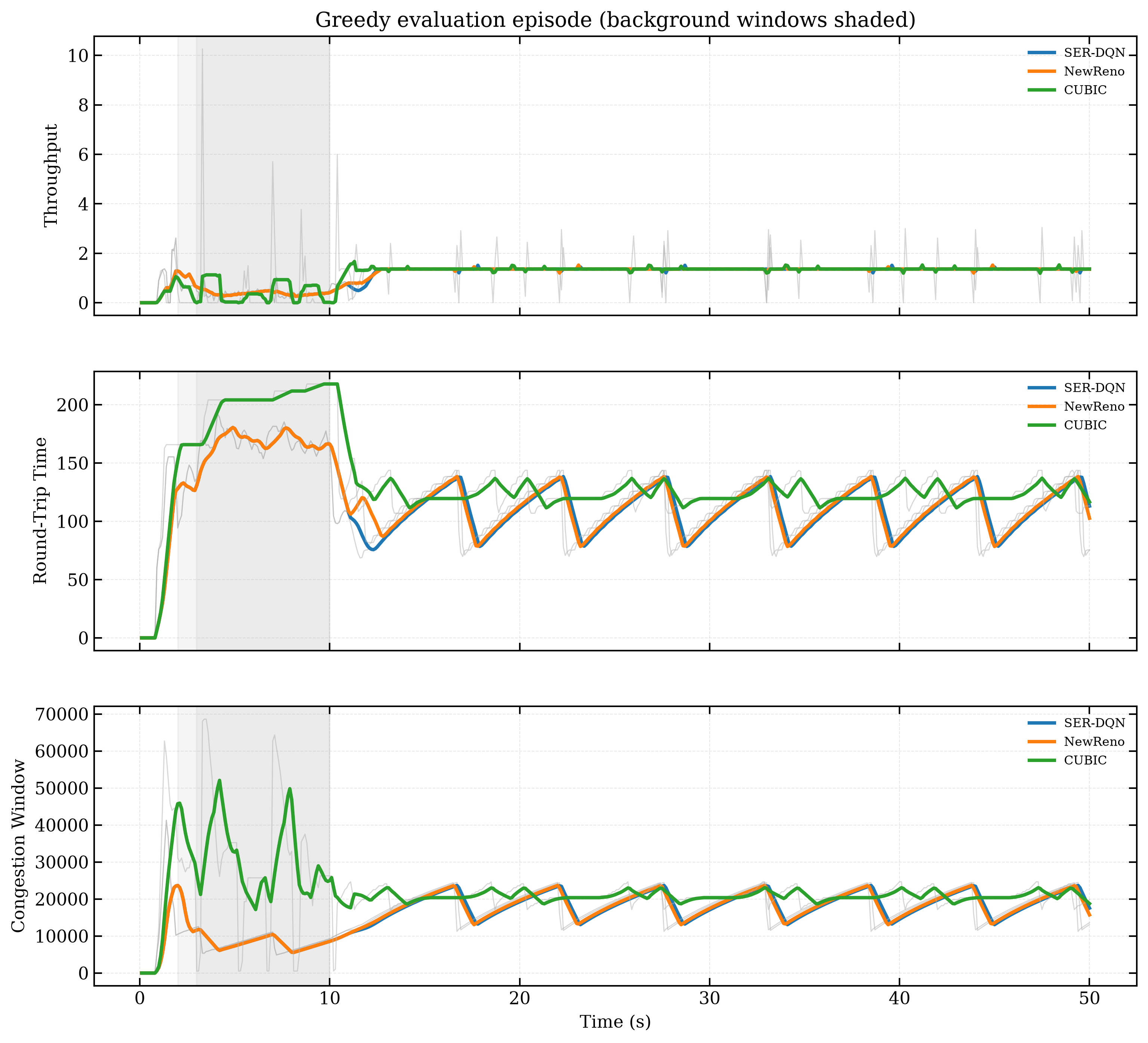} 
\caption{Baseline time-series comparison over one greedy evaluation
episode: throughput, RTT, and cwnd/sending rate for SER-DQN versus New
Reno and CUBIC, with background-traffic windows shaded.}
\label{fig:baseline-ts}
\end{figure}

\begin{figure}[t]
\centering
\includegraphics[width=0.8\textwidth]{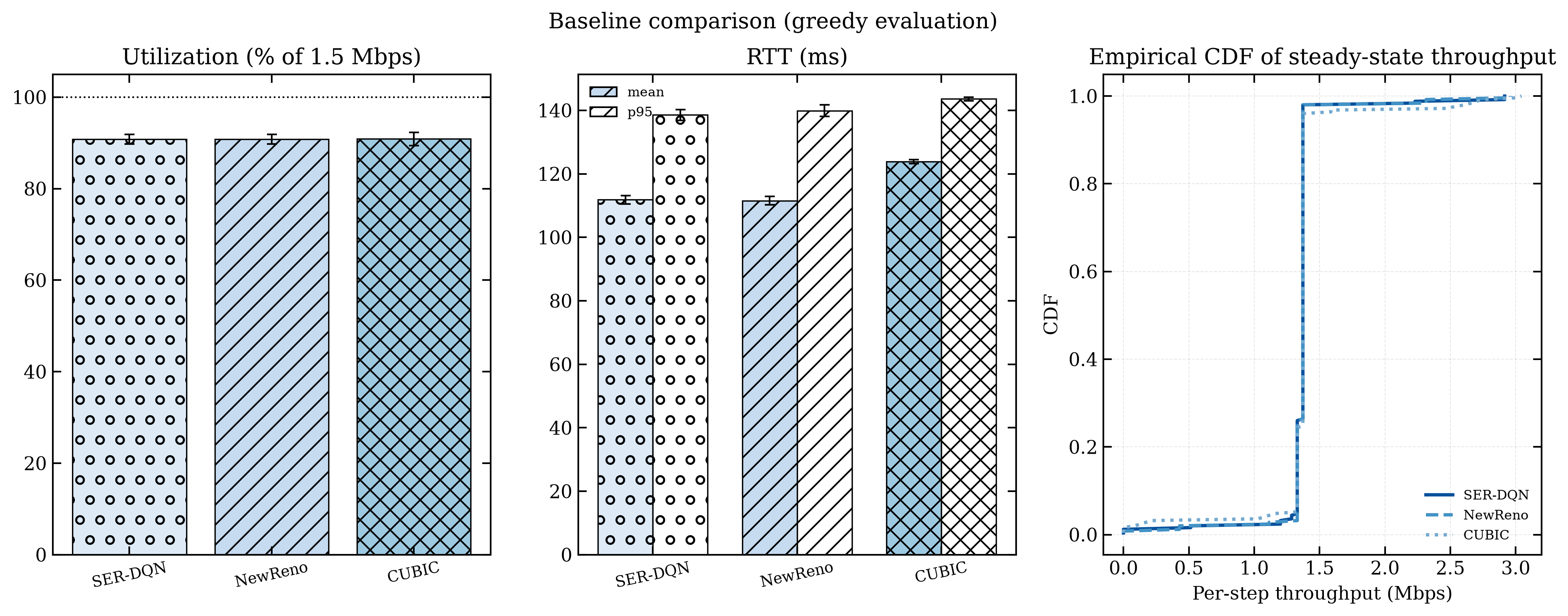} 
\caption{Baseline summary under the saturated-offer protocol:
utilization, mean/95th-percentile RTT, and the empirical CDF of
steady-state per-step throughput (bars: steady-state means; error bars:
$\pm$1 standard error over the per-step samples, bootstrap for the 95th
percentile).}
\label{fig:baseline-summary}
\end{figure}

Protocol: the trained SER-DQN policy ($\varepsilon = 0$) is compared
against New Reno and CUBIC on the same topology and seeds. Every
controller's flow offers a saturated 10\,Mbps demand (the agent's rate
ceiling), so the bottleneck, not the application, gates throughput for
all three. Goodput, mean and 95th-percentile RTT, and loss rate are
reported over the steady-state window (Figs.~\ref{fig:baseline-ts}
and~\ref{fig:baseline-summary}; Table~\ref{tab:baseline}). A
comparison against learned controllers (Aurora~\cite{jay2019},
Orca~\cite{orca}) is deliberately omitted: the ablation arms A1/A2
are already value-based learned controls under identical state,
action, and reward definitions, and a cross-implementation comparison
would confound the operator under study with unrelated design
differences.

Table~\ref{tab:baseline} tabulates the steady-state KPIs over the
second half of the episode ($t \in [25, 50]$\,s). With demand no longer
the limiting factor, the three controllers converge on the same
operating point: a mean goodput of 1.362\,Mbps for SER-DQN against
1.363\,Mbps for CUBIC and 1.362\,Mbps for New Reno (90.8--90.9\% of the
bottleneck), and zero steady-state drops for all three. The learned
policy therefore matches the throughput of the classical loss-based
controllers while keeping the loss counter at zero. The differentiation
appears in latency: SER-DQN's mean RTT (111.8\,ms) is $9.7\%$ below
CUBIC's (123.9\,ms) and level with New Reno's (111.5\,ms), and its
95th percentile (138.6\,ms) is the lowest of the three; per-step
throughput is comparably steady (standard deviation 0.25\,Mbps against
0.24 for New Reno and 0.34 for CUBIC). Under the saturated protocol
the learned controller is on par with the AIMD-family baselines
in delivered goodput and improves on CUBIC's delay at equal loss, a parity result consistent with the operator analysis of
Section~\ref{sec:stability}. This answers RQ1: on throughput and loss
the greedy policy matches the classical controllers rather than
surpassing them, and its improvement is latency-specific (confined to
CUBIC).

\begin{table}[t]
\centering
\footnotesize
\setlength{\tabcolsep}{3pt}
\caption{Steady-state baseline KPIs (greedy policy, $\varepsilon=0$;
$t \in [25, 50]$\,s of the evaluation episode; 1.5\,Mbps bottleneck).
$\Delta$ is the relative change of SER-DQN with respect to CUBIC, the
stronger baseline. Loss rate is the per-step drop count averaged over
the window.}
\label{tab:baseline}
\begin{tabular}{@{}lcccc@{}}
\toprule
 & \textbf{New Reno} & \textbf{CUBIC} & \textbf{SER-DQN} &
\boldmath$\Delta$ \\
\midrule
Goodput (Mbps)         & 1.362 & 1.363 & 1.362 & $-0.1\%$ \\
Utilization (\%)       & 90.8  & 90.9  & 90.8  & $-0.1$\,pp \\
Mean RTT (ms)          & 111.5 & 123.9 & 111.8 & $-9.7\%$ \\
95th-pct.\ RTT (ms)    & 139.9 & 143.6 & 138.6 & $-3.5\%$ \\
Loss rate (drops/step) & 0     & 0     & 0     & $0$ \\
\bottomrule
\end{tabular}
\end{table}

\subsection{Ablation Study}
\label{sec:ablation}
Three operator arms are trained under identical seeds and schedules
(Table~\ref{tab:arms}):
\begin{table}[t]
\centering
\footnotesize
\setlength{\tabcolsep}{3pt}
\caption{Operator-ablation arms. All arms share the SER-DQN state,
action, reward, and training schedule and differ only in the bootstrap
target, which replaces the standard deterministic Bellman backup; A3 is
the full SER-DQN operator of Eq.~\ref{eq:ser}.}
\label{tab:arms}
\begin{tabular}{@{}l p{3.15cm} l@{}}
\toprule
\textbf{Arm} & \textbf{Target} & \textbf{Isolates} \\
\midrule
A1 & $r + \gamma(1-d)\,\Qt(s',a^{*})$ & vanilla Double DQN baseline \\
A2 & $r + \gamma(1-d)$ $\cdot\,(\Vsoft + \sigma\Delta W)$ & additive
soft-diffusion \\
A3 & $r + \gamma(1-d)\,\Qt(s',a^{*})$ $\cdot(\Vsoft + \sigma\Delta W)$ &
SER-DQN (full) \\
\bottomrule
\end{tabular}
\end{table}
The comparison A3$-$A1 attributes the full design (RQ2), and A3$-$A2
isolates the multiplicative composition. Table~\ref{tab:armkpi} reports
the greedy-evaluation KPIs per arm. A1 and A2 are indistinguishable at
this sample size (goodput $1.340 \pm 0.039$ versus
$1.325 \pm 0.033$\,Mbps). A3 attains the lowest mean RTT
(104.2\,ms against 110.4/109.9\,ms) and the lowest 95th percentile, but
its goodput averages $1.239 \pm 0.106$\,Mbps and its seed variance is
roughly three times A1's, so the multiplicative composition does not
increase greedy goodput in this single-topology regime. For RQ2, then,
the coupling does not buy raw goodput: what the full operator
guarantees, per Proposition~\ref{prop:stab}, is a bounded, loss-free
target process at equal or better latency. The saturated-offer protocol
exercises only the queueing-delay component of the aleatoric
uncertainty the operator models; regimes with loss events and bandwidth
transients are where a separation between the arms would plausibly
appear, and their evaluation remains future work. The reward-function
ablation (linear versus normalized versus logarithmic-ratio,
Section~\ref{sec:reward}) is likewise part of the ongoing campaign.

\begin{table}[t]
\centering
\footnotesize
\setlength{\tabcolsep}{3pt}
\caption{Greedy-evaluation KPIs per operator arm (mean $\pm$ standard
deviation over three seeds; steady-state window $t \in [25, 50]$\,s;
1.5\,Mbps bottleneck). All arms run loss-free.}
\label{tab:armkpi}
\begin{tabular}{@{}lccc@{}}
\toprule
 & \textbf{A1 (DDQN)} & \textbf{A2 (additive)} & \textbf{A3 (full)} \\
\midrule
Goodput (Mbps)      & 1.340\,$\pm$\,0.039 & 1.325\,$\pm$\,0.033 & 1.239\,$\pm$\,0.106 \\
Utilization (\%)    & 89.3\,$\pm$\,2.6    & 88.3\,$\pm$\,2.2    & 82.6\,$\pm$\,7.1 \\
Mean RTT (ms)       & 110.4\,$\pm$\,2.2   & 109.9\,$\pm$\,1.6   & 104.2\,$\pm$\,5.8 \\
95th-pct.\ RTT (ms) & 139.0\,$\pm$\,0.8   & 139.0\,$\pm$\,0.8   & 138.5\,$\pm$\,0.0 \\
Loss (drops/step)   & 0                   & 0                   & 0 \\
\bottomrule
\end{tabular}
\end{table}

\subsection{Operator Stress Tests}
\label{sec:stress}
\begin{figure}[t]
\centering
\includegraphics[width=0.75\textwidth]{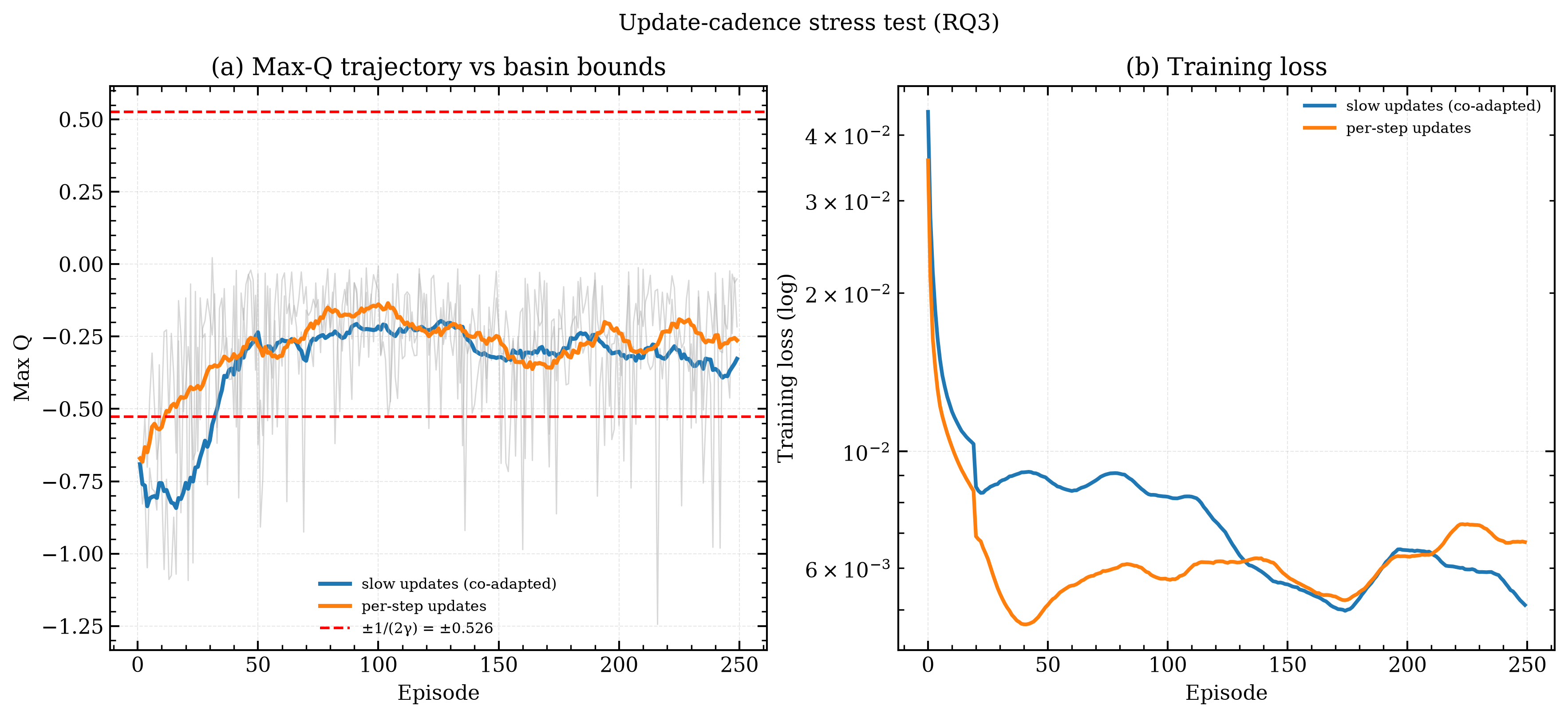} 
\caption{Update-cadence stress test: max-Q trajectories under the
co-adapted slow schedule versus per-step soft updates, with the
$\pm 1/(2\gamma)$ basin bounds drawn; companion training-loss panel.}
\label{fig:cadence}
\end{figure}

\begin{figure}[t]
\centering
\includegraphics[width=0.7\textwidth]{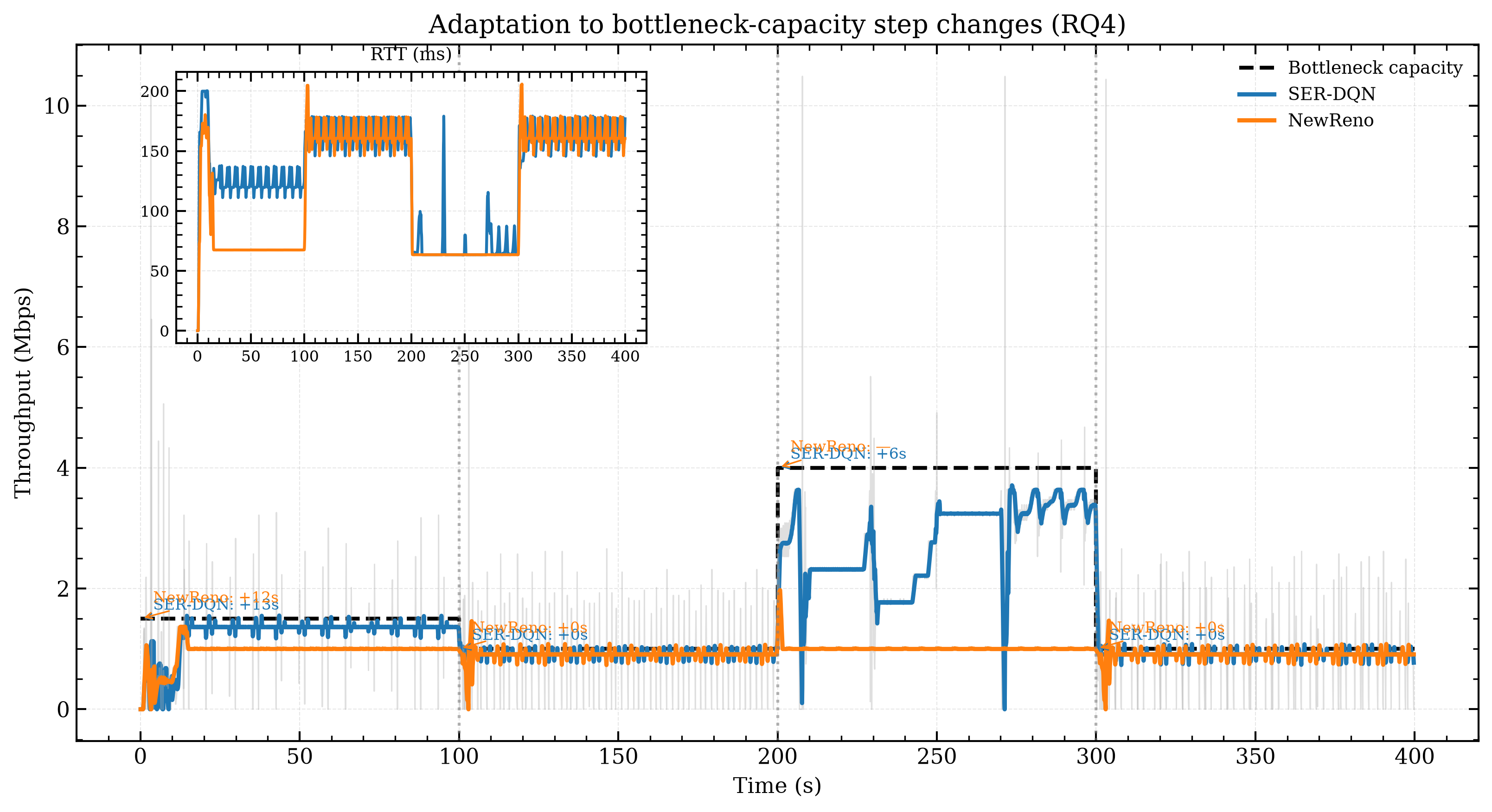} 
\caption{Bandwidth step-change adaptation: throughput versus time under
the capacity staircase $1.5 \rightarrow 1.0 \rightarrow 4.0 \rightarrow
1.0$\,Mbps, one line per method, with re-convergence delays annotated and
the RTT response as an inset.}
\label{fig:bandwidth}
\end{figure}

\begin{enumerate}
\item \textbf{Update-cadence stress (RQ3):} per-step soft updates
  ($\tau = 0.005$ every step) are compared against the co-adapted slow
  schedule, probing the stability claim of
  Section~\ref{sec:stability} through max-Q trajectories
  (Fig.~\ref{fig:cadence}). Across 250 episodes neither cadence
  approaches the divergence boundary: max-$Q$ peaks at $+0.02$ (slow)
  and stays negative throughout (per-step), both trajectories settle
  in the stable band (mean of the final 20 episodes $-0.33$ slow,
  $-0.26$ per-step), and the negative excursions to $-1.24$ (slow) and
  $-0.98$ (per-step) remain inside the convergence region
  $|q_0| < q^{*}_{+}$ of Proposition~\ref{prop:stab}, whose boundary
  is the positive unstable root. Training loss is comparable between
  cadences. The answer to RQ3 is therefore affirmative for the basin
  property in the evaluated environment; the co-adapted slow schedule
  is retained as the conservative, analysis-backed default, and the
  cadence contingency under stronger stochastic excitation remains
  untested.
\item \textbf{Dynamics (RQ4):} step changes of bottleneck bandwidth
  ($1.5 \rightarrow 1.0 \rightarrow 4.0 \rightarrow 1.0$\,Mbps,
  following~\cite{ascrl,ketabi2023}) are applied while measuring
  re-convergence time (Fig.~\ref{fig:bandwidth}). Both controllers run
  with the saturated 10\,Mbps offer and track the staircase. The
  1.0\,Mbps steps are re-converged within one measurement step by both
  controllers, and the initial ramp is comparable (+12\,s New Reno,
  +13\,s SER-DQN). The 4\,Mbps step separates them: SER-DQN
  re-converges in 6\,s and averages 2.76\,Mbps across the step, while
  New Reno never reaches 90\% of the new capacity (segment mean
  1.01\,Mbps, per-step peaks capped near 2.6\,Mbps by
  additive-increase window growth against the 20-packet buffer), with zero drops for both controllers; the gap is congestion-control
  behavior rather than loss response. The answer to RQ4 is that, with
  offered load equalized, SER-DQN adapts as fast as New Reno at every
  step and is the only one of the two that exploits the enlarged
  bottleneck.
\end{enumerate}

\section{Discussion and Limitations}
\label{sec:limits}

\textbf{Scope of the claims.} The fixed point of the multiplicative
operator is not the return of any fixed policy; Q magnitudes are
compressed by design (Proposition~\ref{prop:stab}) and carry ranking
information only. Claims of learning are therefore grounded exclusively
in policy-level metrics. The GBM term is zero-mean conditional on the
successor value and is accordingly a variance-injecting regularizer that
smooths value estimates, not a mechanism that anticipates specific
network jitter. We adopt this conservative characterization deliberately;
the zero-mean noise term cannot support stronger claims of distributional
robustness. The ablation campaign (Table~\ref{tab:armkpi}) shows that
the coupling does not improve greedy goodput relative to arms A1 and A2
in the evaluated regime; its measured advantages are the lowest mean
RTT among the arms and the stability guarantees of
Proposition~\ref{prop:stab}, and the goodput question in loss-prone,
transient regimes remains open.

\textbf{Technical limitations.} The observation normalization employs
hardcoded ceilings (cwnd 2\,MB, RTT 100\,ms, throughput 5\,Mbps, loss
100) tied to the present topology; porting to different bottlenecks
requires re-scaling, and dynamic, capacity-relative normalization remains
future work. Training
employs a single topology with a fixed background-traffic schedule;
generalization across topologies and traffic patterns (the central challenge identified in~\cite{jay2019}) is not yet evaluated. The action
space modulates the application sending rate above a conventional TCP
stack rather than replacing socket-level congestion control, which bounds
achievable behavior by the underlying stack's congestion window.

\textbf{Deployment considerations.} Learned congestion controllers risk
aggressiveness toward coexisting classical flows; coexistence evaluations
(SER-DQN against CUBIC and BBR at shared bottlenecks) are required before
any deployment claims are advanced~\cite{jay2019,wei2021}.

\section*{Acknowledgements}
The experiments reported in this paper were conducted on
CloudLab~\cite{cloudlab}.

\section{Conclusion and Future Work}
\label{sec:conclusion}
This paper has presented SER-DQN, a DQN-based congestion controller whose
training target couples a Double-DQN action-value gain with an
entropy-softened state value and a value-scaled Brownian increment,
thereby modeling both policy-width (epistemic) and proportional
environmental (aleatoric) uncertainty within a single multiplicative
bootstrap. The operator's dynamics have been characterized: quadratic fixed points, a stable basin, and a divergence boundary. Its stability is structurally tied to a deliberately slow
target-network schedule. An ns-3/OpenGym implementation on a contended
three-flow dumbbell demonstrates stable training with near-bottleneck
utilization. Quantitatively, on the fixed 1.5\,Mbps bottleneck
SER-DQN matches New Reno and CUBIC at 1.36\,Mbps (90.8\% utilization)
with zero steady-state losses and a 9.7\% lower mean RTT than CUBIC,
and the operator ablation confirms loss-free greedy operation for
every target variant at 83--89\% utilization. The bandwidth staircase
shows where the proportional design pays off: with identical
10\,Mbps offers, SER-DQN re-converged within 6\,s of the
1.0$\rightarrow$4.0\,Mbps expansion and averaged 2.76\,Mbps across
that step at zero drops, the only tested controller to exploit the enlarged bottleneck, while New Reno, its additive window growth
capped near 2.6\,Mbps by the 20-packet buffer, never reached 90\% of
the new capacity. On a fixed link the stochastic target holds parity
with the classical controllers; when capacity moves, it adapts
proportionally and captures throughput that additive window growth
cannot reach.

Future work comprises: (1)~completion of the ablation and baseline
campaigns defined in Section~\ref{sec:eval}; (2)~capacity-relative state
normalization and a learned queueing-delay feature; (3)~Boltzmann
exploration over $Q/\alpha$ to complete the
maximum-entropy formulation; (4)~state-dependent diffusion $\sigma(s')$
scaled by observed RTT variance, converting the GBM term from a generic
regularizer to a measured aleatoric model; (5)~multi-flow fairness and
coexistence with CUBIC and BBR; (6)~topological generalization
(leaf-spine, fat-tree) following~\cite{ascrl}; and (7)~transfer to
emulation (Mininet) and kernel testbeds.

\end{document}